\documentclass[lettersize,journal]{IEEEtran}
\usepackage{amsmath,amsfonts}
\usepackage{algorithmic}
\usepackage{algorithm}
\usepackage{array}

\usepackage{textcomp}
\usepackage{stfloats}
\usepackage{url}
\usepackage{verbatim}
\usepackage{graphicx}
\usepackage{cite}
\usepackage{xcolor}
\usepackage[normalem]{ulem}
\usepackage{graphicx}

\usepackage{graphicx}
\usepackage[caption=false,font=normalsize,labelfont=sf,textfont=sf]{subfig}
\usepackage{caption}
\usepackage{booktabs}
\usepackage{multirow}

\usepackage{xurl}
\usepackage[hidelinks,breaklinks=true]{hyperref}
\begin{document}

\title{The Overlooked Potential of Memory Sharing in Serverless Computing}

\author{Suraj Kumar Ojha, Rikesh Niroula, Xiaoning Ding
\thanks{\textit{Suraj Kumar Ojha and Rikesh Niroula contributed equally to this work and share first authorship.}}
\thanks{The authors are with the New Jersey Institute of Technology, New Jersey, USA. Email: \{so299, rn382,xiaoning.ding\}@njit.edu.}}

\maketitle

\begin{abstract}

Retaining warm containers introduces a fundamental trade-off between memory efficiency and invocation performance in serverless computing. The extensive commonality of runtimes, libraries, dependencies, and application state across containers suggests substantial potential for memory sharing. Modern operating systems already provide mechanisms for exploiting this commonality. Surprisingly, the potential of native memory sharing remains largely overlooked: serverless frameworks often treat container memory requirements as additive, implicitly assuming no sharing; meanwhile, considerable research effort has focused on specialized memory-saving mechanisms that introduce additional complexity or runtime overhead.

To understand this overlooked opportunity and its significance, this paper investigates both the sources of memory commonality in serverless workloads and the factors governing its realization as physical memory sharing. It identifies that same-function concurrency, a major contributor to warm-container memory demand, creates particularly abundant and persistent sharing opportunities. However, even among nearly identical execution environments, much of the common state can remain unshared. We find that multiple system- and runtime-level factors can independently prevent otherwise identical memory pages from being shared, and jointly addressing these factors may increase memory sharing from below 4\% to above 90\%. Trace-driven simulations shows that accounting for memory sharing allows the platform to keep more containers warm under the same memory budget, reducing the cold-start rate from about 10\% to nearly zero.

These findings highlight the critical importance of explicitly exploiting native memory sharing in serverless resource management to improve both memory efficiency and invocation performance.

\end{abstract}


\section{INTRODUCTION}

\IEEEPARstart{S}{erverless} computing has gained widespread adoption by allowing developers to focus on application logic while cloud platforms manage resource provisioning, scaling, and execution. This model combines elasticity with pay-as-you-go pricing: computing resources are provisioned on demand,
and users pay only for the resources consumed during execution
However, on-demand provisioning means that an initialized execution environment may not be available when a function is invoked. In such cases, the platform must create and initialize a new container before execution. This process, known as a cold start, can significantly increase invocation latency due to container creation, loading of language runtimes and dependencies, and initialization of function state.

To mitigate cold-start latency, serverless platforms either initialize containers in advance and/or retain initialized containers in memory after execution \cite{lin_mitigating_2019}. These warm containers can serve subsequent invocations without repeating the initialization process. However, maintaining warm containers comes at a cost: they continue to consume physical memory even while idle \cite{xu_faasmem_2024, akkus_sand_2018, medes}. Given limited memory capacity, serverless platforms face a fundamental trade-off between warm-container retention and memory efficiency.

One promising approach to alleviating this trade-off is to exploit physical memory sharing among coexisting containers. These containers may retain common memory contents, including runtimes, libraries, datasets, and application states. Modern operating systems already support such sharing 
by mapping virtual pages with identical contents across containers to a single physical page~\cite{ksm_linux}. Such native memory sharing can reduce the aggregate physical memory footprint of warm containers without requiring transformations of container state or additional specialized deduplication mechanisms.

Despite this commonality and the OS mechanisms available to exploit it, serverless frameworks often assume additive memory costs, while much research has focused on developing
specialized memory sharing mechanisms. In practice, serverless frameworks treat each container as an independent memory consumer when making retention, eviction, and placement decisions~\cite{fuerst_faascache_2021, xu_faasmem_2024, liu_concurrency-informed_2025}. When containers share physical pages, this approach can overestimate the memory required to keep them warm.

At the same time, considerable research effort has focused on specialized mechanisms for exploiting memory commonality across containers.  
Medes~\cite{medes} converts warm containers into compact, deduplicated states but requires restoration before serving subsequent invocations. 
RainbowCake~\cite{yu_rainbowcake_2024} exploits commonality across functions by reusing partially initialized containers. 
UPM~\cite{qiu2023upm} uses application guidance to accelerate page merging during function executions,
where opportunities for sustained memory sharing may be limited by short-lived allocations and input-dependent memory contents. Despite these efforts, little is known about how much physical memory coexisting warm containers can already share through native operating system mechanisms without incurring the additional overhead of specialized approaches.

To quantify this overlooked opportunity, this paper systematically characterizes native memory sharing among idle warm containers.
We first show that instances of the same function offer substantially greater opportunities for sharing than containers running different functions. Pairwise memory sharing averages 70.5\% for same-function pairs and 6.9\% for different-function pairs. In addition to identical runtimes and libraries, these instances may share function code and initialized application state. Once a worker hosts one instance of a function, retaining a second can therefore require only a fraction of the physical memory occupied by the first.

We further identify same-function concurrency as both a major contributor to warm-container memory demand and a significant source of memory-sharing opportunities. While sequential invocations of a function can reuse a single container, concurrent invocations may require multiple instances that remain resident after execution. Effectively exploiting the extensive memory commonality among these instances could substantially alleviate the memory demand arising from same-function concurrency.
Our analysis of production serverless traces from Azure~\cite{azure_functions_trace_2019} and Huawei~\cite{how_does_it_function_huawei_socc_2023} reveals substantial concurrency among invocations of the same function. In the Huawei trace, functions exhibiting concurrency account for nearly 98\% of estimated resident memory demand across all evaluated retention intervals.

The paper further demonstrates that these sharing opportunities can persist long after concurrent execution subsides and are largely insensitive to variations in invocation inputs. During execution, 
containers may allocate temporary memory whose contents depend on individual invocations and their inputs. In contrast, idle warm containers retain common runtimes, libraries, function code, and initialized application state for extended periods. Even when individual invocations are brief, 
reusing the same instances across successive bursts can keep them resident together on a worker 
for longer than a single idle timeout. This persistence over time and stability across inputs not only give the operating system more time to identify and merge identical pages in the background but also extend the period over which the resulting memory savings can be sustained.

Even when containers retain common initialized state, as our study shows system and runtime mechanisms introduce significant variability in the representation and placement of logically identical 
data, preventing the operating system from recognizing their commonality or sharing memory space. More importantly, we find that multiple sources of variability can independently prevent the same memory pages from being shared. Because OS requires byte-identical pages, eliminating one source of variability may have little effect if others persist. For example, eliminating differences in memory addresses cannot enable the sharing of pages that still contain different hash values or inconsistently placed data. We systematically investigate the individual and combined effects of four system- and runtime-level factors on memory sharing. Jointly addressing these factors substantially improves memory sharing over the best individual optimization, increasing memory sharing to above 90\% for six out of eight benchmarks used in the study.

Finally, our trace-driven simulation shows that overlooking native memory sharing can itself lead to unnecessary cold starts. By counting shared pages multiple times, additive memory accounting may cause platforms to evict warm containers even when sufficient physical memory remains available. Native OS memory sharing reduces average memory use by 55.5\% relative to additive accounting, and optimizing sharing further increases these savings to 95.2\%. Under a 256 GiB memory budget, accounting for the memory sharing allows the platform to keep more containers warm, reducing the cold-start rate from about 10\% to nearly zero.

In summary, this paper makes the following contributions: 1) we identify same-function concurrency as both a major contributor to warm-container memory demand and a source of substantial memory-sharing opportunities; 2) We characterize the stability of native memory sharing across varying invocation inputs and successive invocations and examine how warm-container retention extends sharing opportunities beyond concurrent execution; 3) we uncover the underlying factors that limit native memory sharing and demonstrate why addressing them individually can leave substantial sharing potential unrealized; 4) we quantify the distinct benefits of accounting for existing memory sharing and further optimizing it, demonstrating their implications for serverless resource management.

The substantial degree of native memory sharing revealed by our study makes it critical for serverless platforms to explicitly account for and exploit such sharing. Incorporating the marginal physical memory costs of individual containers into memory accounting, placement, retention, and eviction decisions could enable serverless platforms to retain substantially more warm containers within existing memory budgets, thereby reducing cold starts and improving invocation performance.

\section{BACKGROUND AND MOTIVATION}
\label{sec:backgroundAndMotivation}

\subsection{Warm Container Management}

Serverless platforms execute function invocations within isolated execution environments, typically containers, that include the language runtime, libraries, dependencies, and function code. When a request arrives, the platform first checks whether an initialized container of the corresponding function is available. If an idle warm container is available, the request can be served using the existing container; otherwise, a new container must be created and initialized, resulting in a cold start. After execution completes, the container is not necessarily terminated. Instead, the platform may retain it in an idle warm state for a certain period, commonly referred to as Time-to-Live (TTL) \cite{shahrad_serverless_in_the_wild_2020, fuerst_faascache_2021}, during which it remains available to serve subsequent invocations without repeating the initialization process.

Efficiently managing these warm containers is an important problem in serverless computing. Existing approaches include keep-alive policies that determine how long containers remain warm \cite{shahrad_serverless_in_the_wild_2020, fuerst_faascache_2021}, caching and eviction policies that select which containers to retain under memory constraints \cite{fuerst_faascache_2021, yu_rainbowcake_2024}, and prewarming techniques that initialize containers before requests arrive \cite{icebreaker, yu_rainbowcake_2024}. Although these approaches differ in how they manage warm containers in memory, their effectiveness is constrained by the available memory capacity. Retaining more containers increases the likelihood of serving requests without cold starts, but each retained container contributes to the platform's memory demand.

\subsection{Memory Management and Native Memory Sharing}
\label{sec: memory_accounting_os_level_sharing}

Serverless memory management involves decisions such as resource budgeting, warm-container retention, eviction, and placement, which depend on estimates of container memory requirements. These requirements are commonly accounted for additively, treating each container as an independent memory consumer without considering potential physical memory sharing among coexisting containers. Although this approach simplifies resource management, it can overestimate aggregate physical memory demand when containers share common runtimes, libraries, dependencies, or application data. Consequently, such overestimation may lead to conservative memory-management decisions, limiting the number of warm containers retained within a fixed memory budget.

Modern operating systems already provide mechanisms for sharing physical memory pages across containers. File-backed pages, such as shared libraries and executable code, can be shared through the page cache when containers map the same underlying files. Additionally, identical anonymous pages can be deduplicated through Kernel Same-page Merging (KSM) \cite{ksm_linux}. KSM periodically scans eligible regions, identifies pages with identical contents, and merges them into a single physical page using copy-on-write (CoW). These mechanisms enable physical memory sharing without requiring additional deduplication mechanisms, provided that the underlying memory pages satisfy the conditions required for sharing.

The opportunities for native memory sharing depend on the nature of the memory contents retained by containers. During function execution, containers may allocate temporary memory whose contents depend on individual invocations and their inputs. Such memory can be short-lived and may be released after execution. In contrast, idle warm containers retain runtimes, libraries, dependencies, function code, and initialized application state for extended periods to serve future invocations. The idle warm state is particularly promising for native memory sharing not only because of the persistence of these memory contents but also because its sharing characteristics remain largely stable across variations in invocation inputs and successive invocations.

To examine the influence of invocation inputs, we measure memory sharing among up to five same-function containers following invocations with identical and different inputs across eight representative serverless benchmarks. Across all evaluated container counts, the maximum absolute difference in memory sharing between the two input conditions is only 3.1 percentage points, with five of the eight benchmarks exhibiting differences below 0.75 percentage points. These results demonstrate that memory sharing in the idle warm state is largely insensitive to variations in invocation inputs.

We further examine whether successive invocations affect memory sharing among idle warm containers by measuring sharing after each of five successive invocations across seven serverless benchmarks. Six benchmarks exhibit variations of at most 0.6 percentage points, with four exhibiting no observed variation. Even OCR, which exhibits the largest variation, experiences a reduction of only 3.1 percentage points. These results demonstrate that memory sharing remains largely stable across successive invocations. Together with its limited sensitivity to invocation inputs, this stability motivates our focus on the idle warm state for characterizing native memory sharing.

\begin{figure}[!t]
    \centering
    \includegraphics[width=0.78\columnwidth]
    {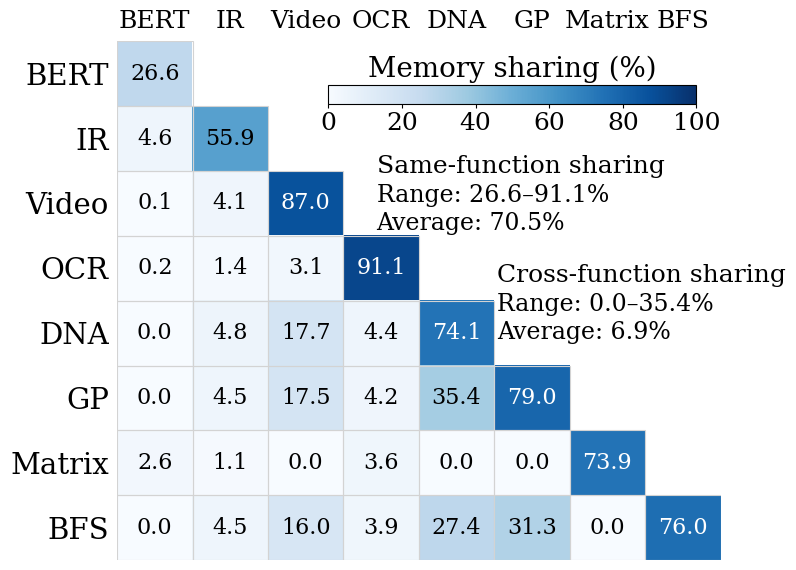}
    \caption{Pairwise memory sharing among same-function and different-function idle warm containers across eight serverless benchmarks.} 
    \vspace{-0.25in}
    \label{fig:cross_function_sharing}
\end{figure}

However, the extent of sharing achievable in the idle warm state depends on the commonality of memory contents across containers. Containers executing different functions may share runtimes, libraries, and dependencies, whereas containers executing the same function may additionally retain identical function code and initialized application data. To examine how these differences influence native memory sharing, Figure~\ref{fig:cross_function_sharing} presents pairwise memory sharing across eight serverless benchmarks, where diagonal entries represent same-function pairs and off-diagonal entries represent different-function pairs. We quantify memory sharing as the percentage reduction in aggregate physical memory consumption relative to the average of the containers' independently measured memory footprints.

The results reveal a substantial disparity in native memory sharing between same-function and different-function container pairs, averaging 70.5\% and 6.9\%, respectively. Same-function pairs exhibit sharing up to 91.1\%, with six of the eight benchmarks achieving over 70\% sharing. In contrast, most different-function pairs exhibit sharing below 5\%, indicating limited memory commonality across functions. A few exceptions exist, particularly among DNA Visualization, Graph PageRank (GP), and Graph BFS, which achieve cross-function sharing of approximately 27–35\%. Despite these exceptions, same-function containers consistently exhibit greater sharing, highlighting substantial opportunities for native memory sharing among containers of the same function.

The practical significance of this opportunity, however, depends on how often multiple instances of the same function coexist in serverless environments. We next examine the workload characteristics that give rise to such coexistence and their implications for warm-container memory consumption.

\subsection{Concurrency and Same-Function Containers}
\label{sec:B&M-concurrencyAndSameFunctionContainers}

Prior studies have shown that serverless workloads often exhibit bursty invocation patterns, where a large number of requests arrive within a short period \cite{shahrad_serverless_in_the_wild_2020}. However, high invocation does not necessarily translate into high concurrency, as some requests may complete before subsequent requests arrive. Instead, concurrency depends on the overlap of function invocations, determined by both their arrival times and execution durations \cite{aws_lambda_concurrency}. To accommodate overlapping invocations, serverless platforms create multiple containers of the same function to execute concurrently. Therefore, understanding function concurrency, rather than invocation frequency alone, is essential for characterizing concurrent container demand.

\begin{figure}[!t]
    \centering
    \subfloat[Azure trace]{
        \includegraphics[width=0.47\columnwidth]
        {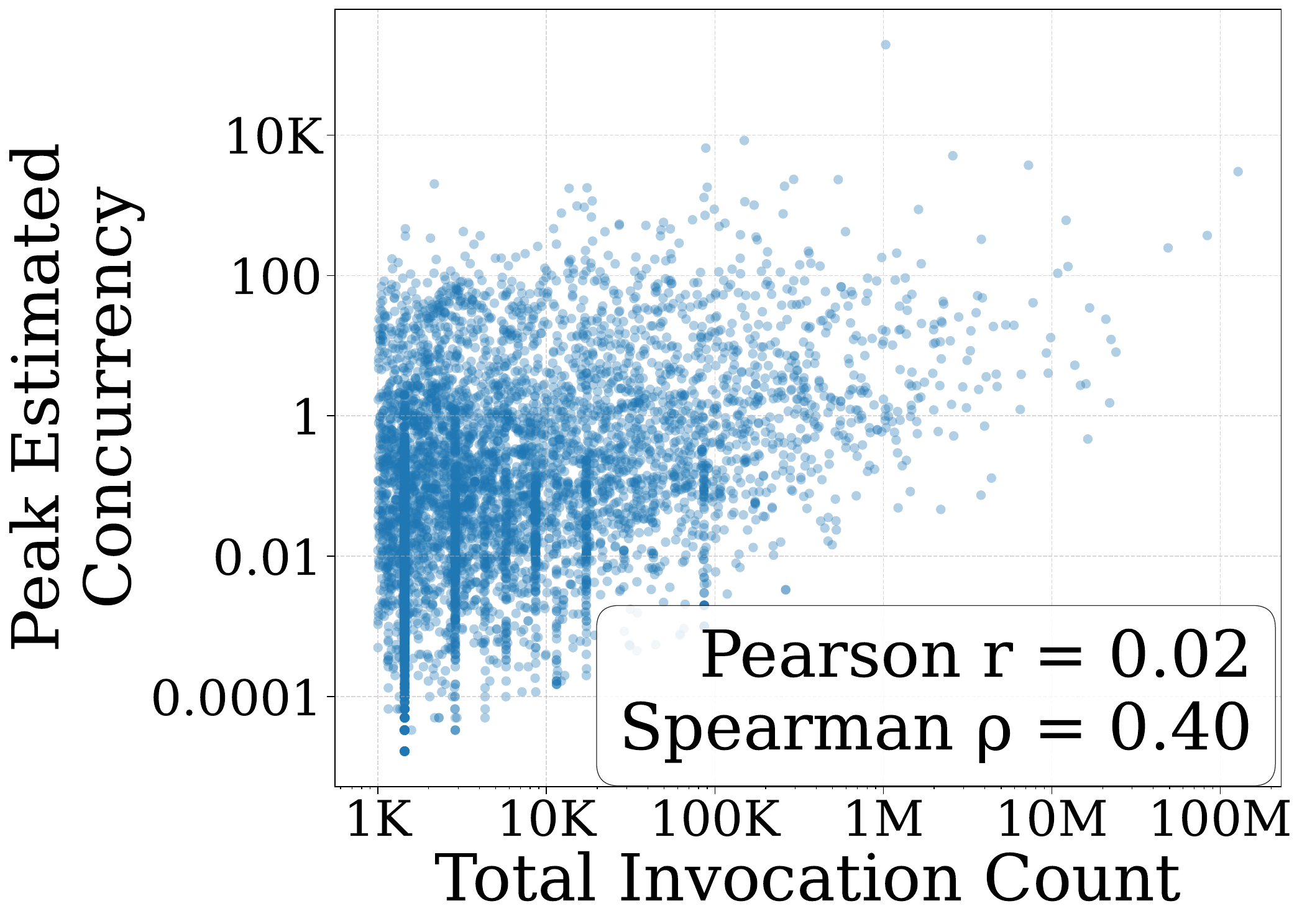}
    }
    \hfill
    \subfloat[Huawei trace]{
        \includegraphics[width=0.47\columnwidth]
        {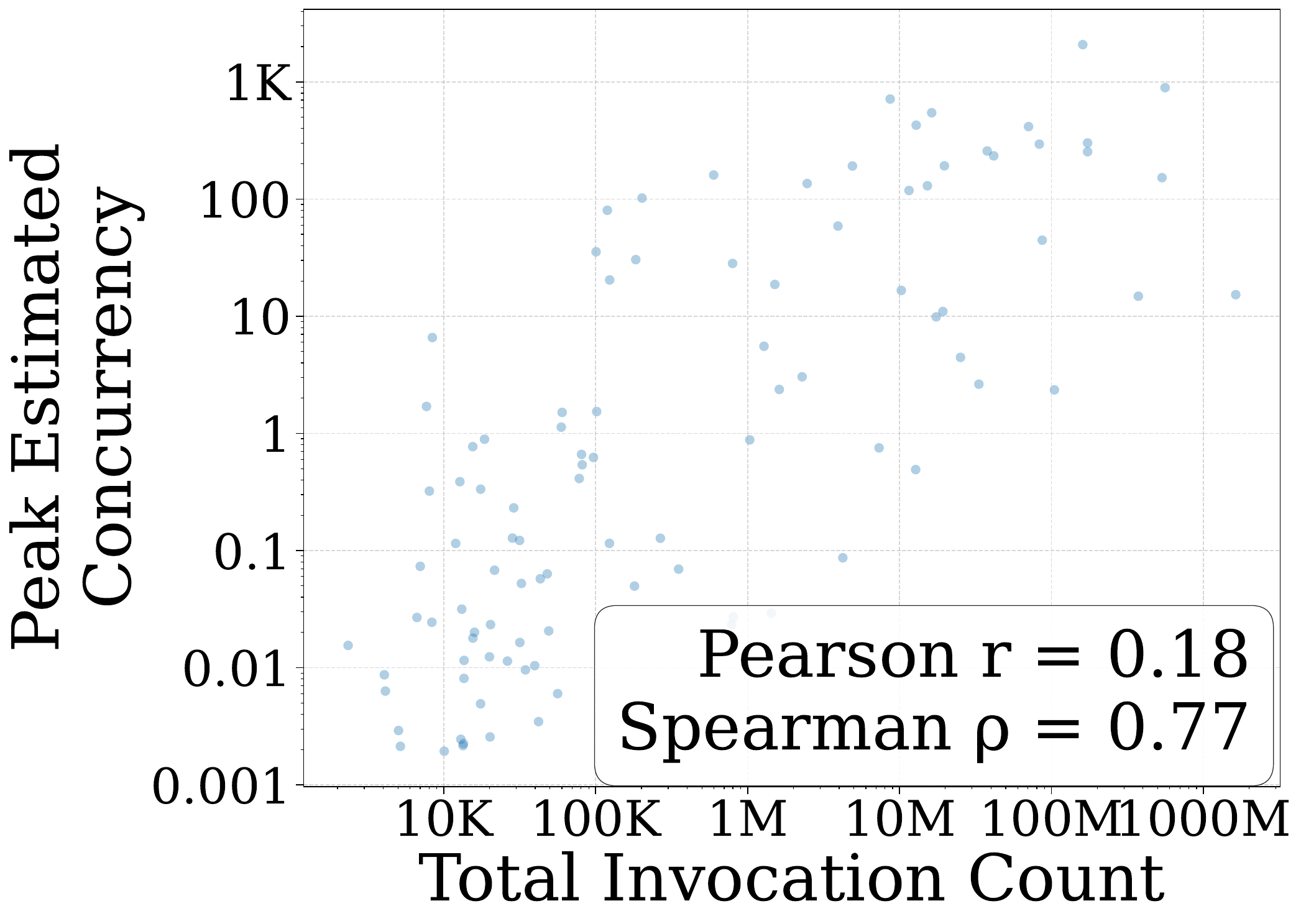}
    }
    \caption{Relationship between total invocation count and peak estimated concurrency across functions.}
    \vspace{-0.25in}
    \label{fig:invocation-count-vs-concurrency}
\end{figure}

\begin{figure}[!t]
    \centering
    \subfloat[Azure trace]{
        \includegraphics[width=0.472\columnwidth]
        {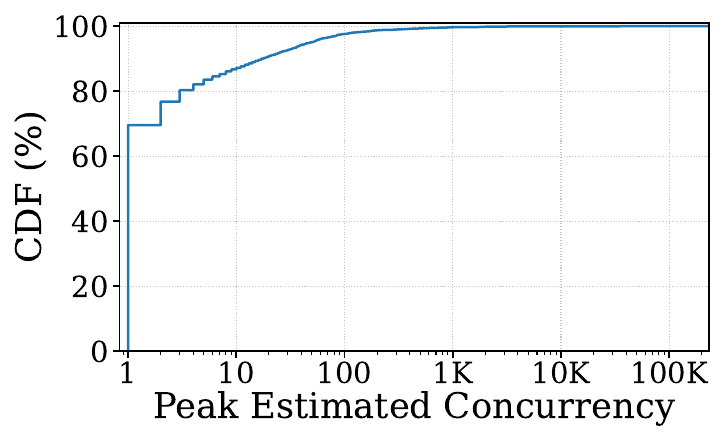}
    }
    \hfill
    \subfloat[Huawei trace]{
        \includegraphics[width=0.472\columnwidth]
        {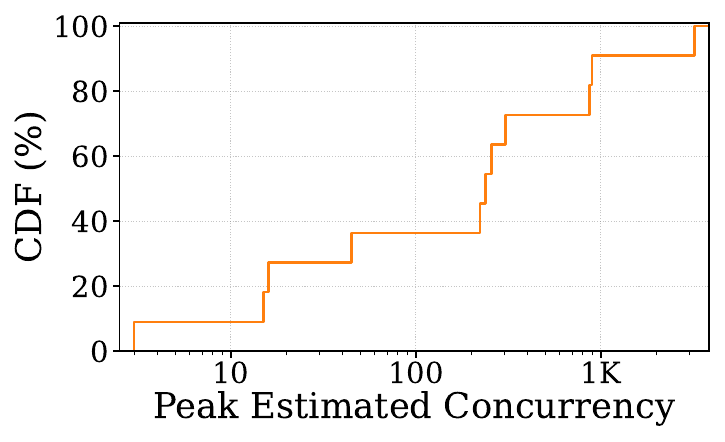}
    }
    \caption{CDF of peak estimated concurrency for the top 10\% most frequently invoked functions in Azure and Huawei traces.}
    \vspace{-0.25in}
    \label{fig:peak-concurrency-cdf}
\end{figure}

To examine whether frequently invoked functions also experience high concurrency, we analyze publicly available Azure~\cite{shahrad_serverless_in_the_wild_2020} and Huawei serverless~\cite{serverless_cold_starts} traces. Figure~\ref{fig:invocation-count-vs-concurrency} reveals a weak linear relationship between total invocation count and peak estimated concurrency, with Pearson correlations of only 0.02 and 0.18 for Azure and Huawei, respectively. In both traces, functions with similar invocation counts exhibit substantially different levels of peak concurrency. Thus, invocation frequency, despite reflecting overall function popularity, is insufficient to reliably estimate concurrent container demand, highlighting the need to examine concurrency directly.

Given the limitations of invocation frequency as an indicator of concurrent demand, an important question is how much concurrency actually exists among functions that dominate serverless workloads. We focus on the top 10\% most frequently invoked functions, which account for approximately 99\% and 93\% of total invocations in the Azure and Huawei traces, respectively. As shown in Figure~\ref{fig:peak-concurrency-cdf},  all selected Huawei functions exhibit peak estimated concurrency exceeding one, with over 90\% exceeding 10 and 63\% exceeding 100. Substantial concurrency is also observed in Azure, where over 30\% of the analyzed functions experience overlapping invocations, with some reaching peak estimated concurrency in the thousands. These findings highlight same-function concurrency as a significant source of both memory demand and memory-sharing opportunities.

Such sharing opportunities can persist even after concurrent execution subsides. Containers provisioned to accommodate overlapping invocations may remain resident in the idle warm state for extended periods, contributing to memory demand while sustaining opportunities for native memory sharing. To assess the significance of these opportunities, we examine the time-averaged proportions of resident containers and their associated memory demand attributable to functions exhibiting concurrency across different retention periods.

\begin{figure}[t]
    \centering
    \includegraphics[width=0.72\linewidth]
    {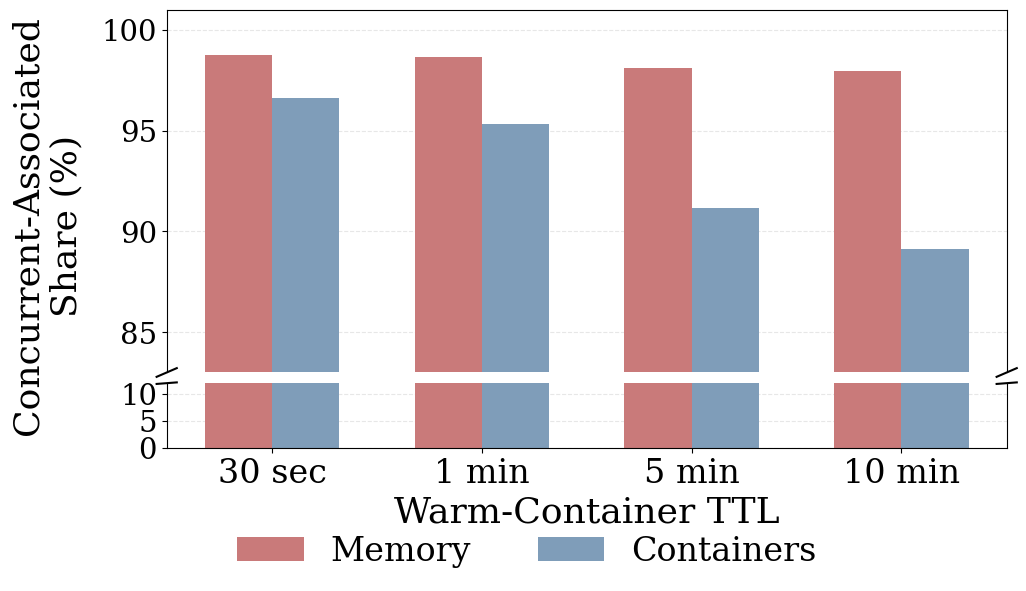}
    \caption{Proportions of resident warm containers and memory associated with functions exhibiting same-function concurrency across different warm-container TTLs.}
    \vspace{-0.22in}
    \label{fig:average_number_memory_concurrency}

\end{figure}

Figure~\ref{fig:average_number_memory_concurrency} reveals that functions exhibiting concurrency dominate both resident container populations and their associated memory demand in the Huawei trace. Across warm-container Time-to-Live (TTL) values ranging from 30 seconds to 10 minutes, these functions account for approximately 89--97\% of resident containers and nearly 98\% of resident memory. Even with a 10-minute TTL (used by OpenWhisk~\cite{ApacheOpenWhisk}), they account for approximately 89\% of resident containers and 98\% of resident memory. Interestingly, although their proportion of resident containers gradually decreases with increasing TTL, their dominance in resident memory demand persists.

The dominance of concurrency-associated memory demand, coupled with the substantially greater sharing observed among same-function containers, highlights an important opportunity for improving serverless memory efficiency. This motivates our investigation into the extent of native memory sharing achievable as multiple same-function idle warm containers coexist in memory.

\subsection{Native Memory Sharing Among Idle Warm Containers}
\label{sec:naturallyOccuringMemorySharing}

As discussed in Section~\ref{sec:B&M-concurrencyAndSameFunctionContainers}, invocation concurrency necessitates multiple container instances of the same function, which may remain resident in the idle warm state after execution. Given the substantial pairwise sharing observed in Section~\ref{sec: memory_accounting_os_level_sharing}, we seek to understand how native memory sharing evolves as the number of coexisting same-function containers increases.

To investigate this, we sequentially create 10 containers of the same function for each of the eight benchmarks and measure their aggregate physical memory consumption in the idle warm state. At each container count, we quantify native memory sharing as the difference between the estimated memory requirement under additive accounting and the measured aggregate memory consumption, expressed as a percentage of the expected memory footprint of the additional containers beyond the first.

\begin{figure}[t]
    \centering
    \includegraphics[width=0.68\linewidth]
    {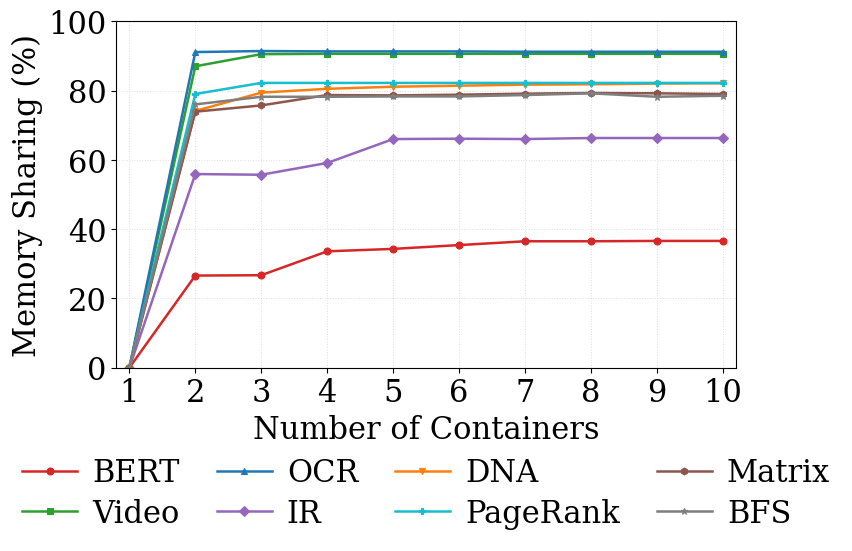}
    \caption{Native memory sharing among same-function idle warm containers as the number of containers increases.}
    \vspace{-0.22in}
    \label{fig:SharingPercentageWRTBaseValues}

\end{figure}

Figure~\ref{fig:SharingPercentageWRTBaseValues} illustrates how native memory sharing evolves as the number of same-function idle warm containers increases. We define memory sharing as zero for a single container, since no inter-container sharing opportunity exists. Substantial memory sharing emerges with the addition of the second container, with further improvements gradually diminishing as more containers coexist. These results demonstrate that the aggregate physical memory consumption of same-function containers grows considerably more slowly than predicted by additive accounting.

Despite these sharing opportunities, the extent of native memory sharing varies widely across benchmarks. While several benchmarks achieve extensive sharing among coexisting containers, others, particularly BERT and Image Recognition, exhibit considerably lower sharing. This disparity highlights that retaining common initialized state alone is insufficient to realize the full potential of native memory sharing.

\section{Factors Affecting Native Memory Sharing}
\label{sec:sustemLevelFactorsLimitingMemorySharing}

\begin{figure}[t]
    \centering
    \includegraphics[width=\linewidth]
    {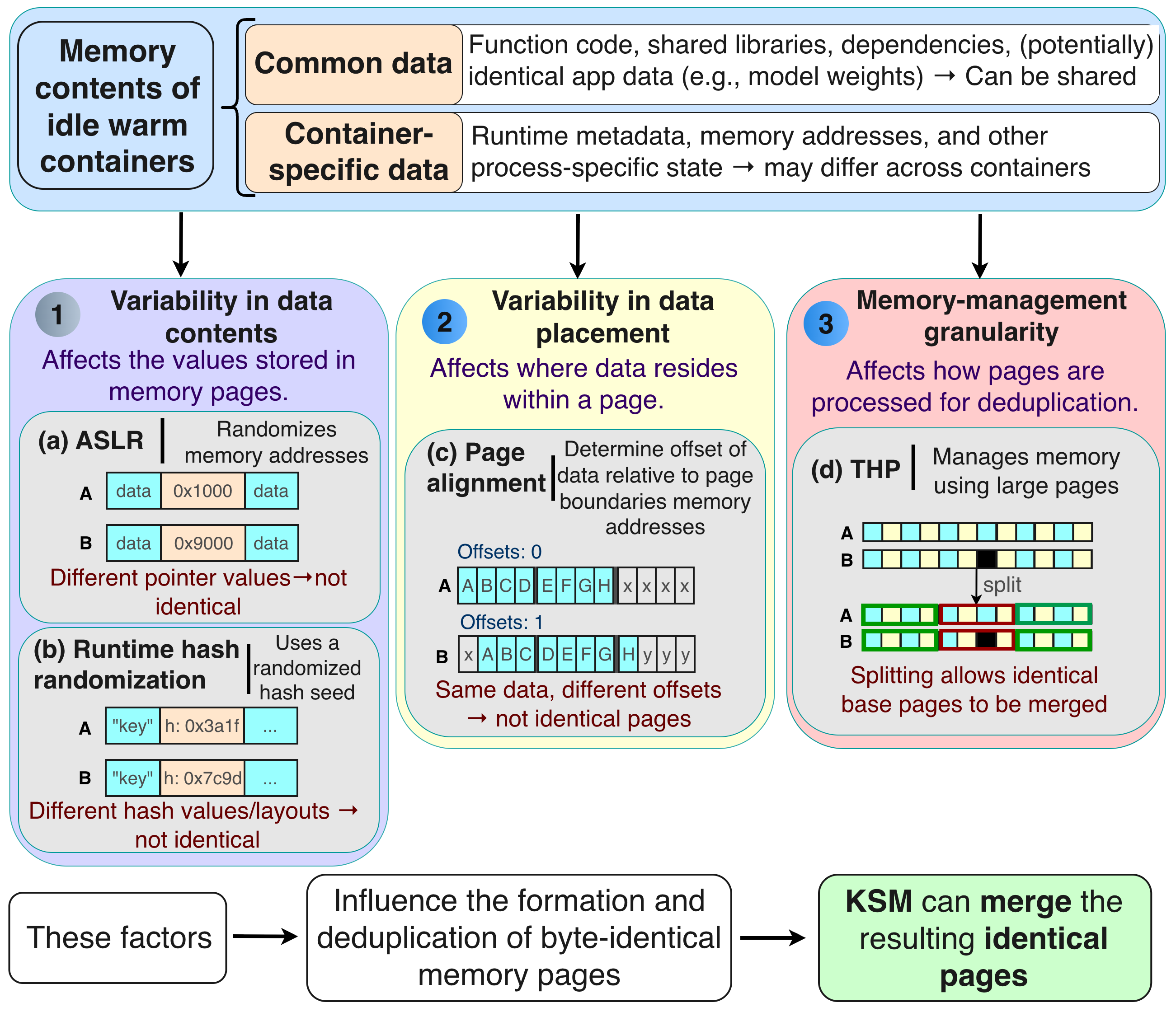}
    \caption{System- and runtime-level factors influencing native anonymous memory sharing.}
    \vspace{-0.22in}
    \label{fig:FactorsLimitingSharing}

\end{figure}

The extent of native memory sharing depends on the nature and organization of the memory contents retained by idle warm containers. As illustrated in Figure~\ref{fig:FactorsLimitingSharing}, these contents can broadly be classified into two categories: common data and container-specific data. Common data includes function code, shared libraries, dependencies, and potentially identical application data such as model weights. Common file-backed pages, such as executable code and shared libraries, can be shared when containers map the same underlying files. In contrast, container-specific data includes runtime metadata, memory addresses, and other process-specific state, which may differ even among containers executing the same function. The presence of such data can introduce differences in otherwise identical memory pages, limiting their potential for sharing.

Common application data and container-specific state may also reside in anonymous memory, which is generally allocated independently across containers. Sharing these anonymous pages requires mechanisms such as Kernel Same-page Merging (KSM), which identifies and merges eligible pages with identical contents \cite{ksm_linux}. Since KSM operates at page granularity, even a single-byte difference can prevent deduplication. However, retaining logically identical data does not necessarily guarantee the formation of byte-identical memory pages or their subsequent deduplication.

As illustrated in Figure~\ref{fig:FactorsLimitingSharing}, we identify three dimensions that influence native anonymous memory sharing: (1) variability in data contents, (2) variability in data placement, and (3) memory-management granularity. The first two influence the formation of byte-identical memory pages, while the third influences how these pages are processed for deduplication. Within these dimensions, we investigate four system- and runtime-level factors: Address Space Layout Randomization (ASLR) and runtime hash randomization, which influence data contents; memory allocation and page alignment, which influence data placement; and Transparent Huge Pages (THP), which influence memory-management granularity.

We first examine variability in data contents, as illustrated in Figure~\ref{fig:FactorsLimitingSharing}\textcircled{1}. \textbf{Address Space Layout Randomization (ASLR)} is a security mechanism that randomizes the locations of a process's stack, heap, and memory-mapped regions to make memory addresses less predictable to attackers \cite{aslr}. Although ASLR improves security, it can also introduce differences in otherwise similar memory pages. As shown in Figure~\ref{fig:FactorsLimitingSharing}(a), two containers may initialize logically identical runtime objects containing pointers that reference different virtual addresses due to ASLR. Consequently, their memory pages may contain different pointer values despite representing the same logical data, preventing KSM from merging these pages.

Another source of variability in data contents originates within language runtimes. \textbf{Runtime hash randomization} is a security mechanism employed by runtimes such as Python to make hash values unpredictable and mitigate hash-collision denial-of-service attacks \cite{python_pep456}. By default, independently initialized Python processes use randomized hash seeds, potentially producing different hash values for logically identical objects, such as strings \cite{python_hashseed}. As illustrated in Figure~\ref{fig:FactorsLimitingSharing}(b), these differences can manifest in stored hash values and the internal organization of hash-based data structures, such as dictionaries and sets. Since such structures are extensively used within language runtimes and their libraries, this variability can arise even in functions that do not explicitly perform hashing. Consequently, even when ASLR is disabled, runtime hash randomization can introduce byte-level differences in otherwise similar memory pages, preventing their deduplication.

Beyond variability in data contents, differences in data placement can also limit native anonymous memory sharing, as illustrated in Figure~\ref{fig:FactorsLimitingSharing}\textcircled{2}. Even when containers retain identical data values, differences in memory allocation layouts may cause these values to reside at different offsets relative to page boundaries. Figure~\ref{fig:FactorsLimitingSharing}(c) illustrates how identical data stored at different offsets produces non-identical memory pages, preventing KSM from merging them. Such differences can arise from memory allocation behavior, including allocation order and alignment. Thus, memory allocation and \textbf{page alignment} influence whether identical data produces byte-identical memory pages eligible for deduplication.

Even when byte-identical base pages exist, memory-management granularity can influence how these pages are processed for deduplication, as illustrated in 
Figure~\ref{fig:FactorsLimitingSharing}\textcircled{3}.
\textbf{Transparent Huge Pages (THP)} enable the operating system to dynamically manage memory using huge pages, commonly 2 MiB instead of conventional 4 KiB pages, to reduce address translation overhead and improve TLB efficiency \cite{linux_thp_docs}. As illustrated in Figure~\ref{fig:FactorsLimitingSharing}(d), large memory regions may contain differences in only a small portion of their contents, while other constituent base pages remain identical. Since KSM operates on base pages, huge pages may need to be split to enable fine-grained deduplication. Thus, THP can influence deduplication processing and overhead without necessarily preventing identical base pages from being shared.

Collectively, these factors influence both the formation of byte-identical anonymous memory pages and their subsequent deduplication. Since their individual and combined effects may vary depending on the memory characteristics of serverless functions, we next experimentally characterize the extent to which each factor influences native anonymous memory sharing and the improvements achievable by addressing them.

\section{Experimental Characterization of Native Memory Sharing}
\label{sec:experimentalStudy}

The extent of native memory sharing among same-function idle warm containers varies considerably across serverless workloads, despite the commonality of their retained memory contents. To understand this variation, we experimentally characterize the effects of the four system- and runtime-level factors identified in Section~\ref{sec:sustemLevelFactorsLimitingMemorySharing}. We examine their individual effects to identify workload-specific limitations on native memory sharing and subsequently evaluate their combined effects to determine whether addressing multiple limitations can further improve sharing.

\subsection{Experimental Setup and Methodology}

\subsubsection{Testbed and Software Configuration}
Experiments were conducted on a virtual machine running Ubuntu 24.04.4 LTS (Noble Numbat) with Linux kernel 6.8.0-111-generic on the x86-64 architecture. The host system was equipped with an Intel Xeon Silver 4210R processor featuring 10 physical cores and 20 hardware threads, along with 64 GB of RAM. The host also ran Ubuntu 24.04.4 LTS. Containers were managed using Docker Engine version 29.1.3. Kernel Same-page Merging (KSM) is enabled unless otherwise specified, with all other KSM parameters kept at their default settings.

\subsubsection{Benchmarks}
We evaluate eight serverless functions from SeBS~\cite{copik_sebs} and FunctionBench~\cite{functionbench}: image recognition (IR), Node.js OCR (OCR), BERT, graph BFS (BFS), graph PageRank (PageRank), video processing (Video), matrix multiplication (Matrix), and DNA visualization (DNA). These benchmarks encompass diverse application domains, including machine learning, graph processing, multimedia processing, and numerical computation, with memory footprints ranging from tens of megabytes to several hundred megabytes. This diversity allows us to characterize native memory sharing across serverless functions with diverse memory characteristics.

\subsubsection{Methodology}

Our experimental methodology builds upon the findings in Section \ref{sec:backgroundAndMotivation}. As demonstrated in Section \ref{sec: memory_accounting_os_level_sharing}, same-function containers exhibit substantially greater memory sharing than different-function containers, while the memory retained in the idle warm state provides persistent sharing opportunities with limited sensitivity to invocation inputs. Furthermore, our trace analysis in Section \ref{sec:B&M-concurrencyAndSameFunctionContainers} reveals that functions exhibiting concurrency account for most of resident warm-container memory demand across the evaluated retention periods. We therefore focus our experiments on native memory sharing among coexisting same-function containers in the idle warm state.

For each benchmark, we sequentially create up to 10 containers of the same function and measure their aggregate physical memory consumption in the idle warm state using cgroup memory statistics. While common file-backed pages are automatically shared through the operating system's page cache, anonymous pages are generally allocated independently and require byte-identical contents for deduplication through KSM. Since the investigated system- and runtime-level factors primarily influence anonymous memory sharing, we focus on anonymous memory to isolate their effects. We establish a baseline with ASLR, runtime hash randomization, and THP enabled, and the default memory allocation configuration. The anonymous memory footprint of the first container is used to estimate the aggregate anonymous memory requirement under additive accounting. At each container count, we quantify anonymous memory sharing as the difference between this additive estimate and the measured aggregate anonymous memory consumption, expressed as a percentage of the estimated anonymous memory requirement of the additional containers beyond the first.

To characterize the influence of the identified factors, we first vary each factor independently while keeping the remaining configurations unchanged. Comparing the resulting memory sharing against the baseline allows us to quantify the contribution of each factor and identify workload-specific limitations on native memory sharing. We subsequently evaluate selected factor combinations to examine their interactions and determine whether their combined effects provide additional sharing benefits beyond those observed individually.

\subsection{Effects of Individual Factors}
\label{sec:individualEffectsOfSystemLevelFactors}

We characterize the individual effects of the four factors identified in Section III, following the three dimensions illustrated in Figure~\ref{fig:FactorsLimitingSharing}: variability in data contents, variability in data placement, and memory page granularity. Beyond quantifying their impact on anonymous memory sharing, we examine the underlying memory characteristics of individual benchmarks to understand why these factors vary in effectiveness across serverless workloads.

\subsubsection{Address Space Layout Randomization (ASLR)}
\label{sec:indiviual_aslr}

We first examine how variability in data contents limits anonymous memory sharing among same-function containers (Figure~\ref{fig:FactorsLimitingSharing}\textcircled{1}). To isolate the influence of address-dependent differences, we disable ASLR while keeping the remaining configurations unchanged and measure anonymous memory sharing among 10 same-function idle warm containers.

\begin{figure}[t]
    \centering
    \includegraphics[width=0.92\linewidth]
    {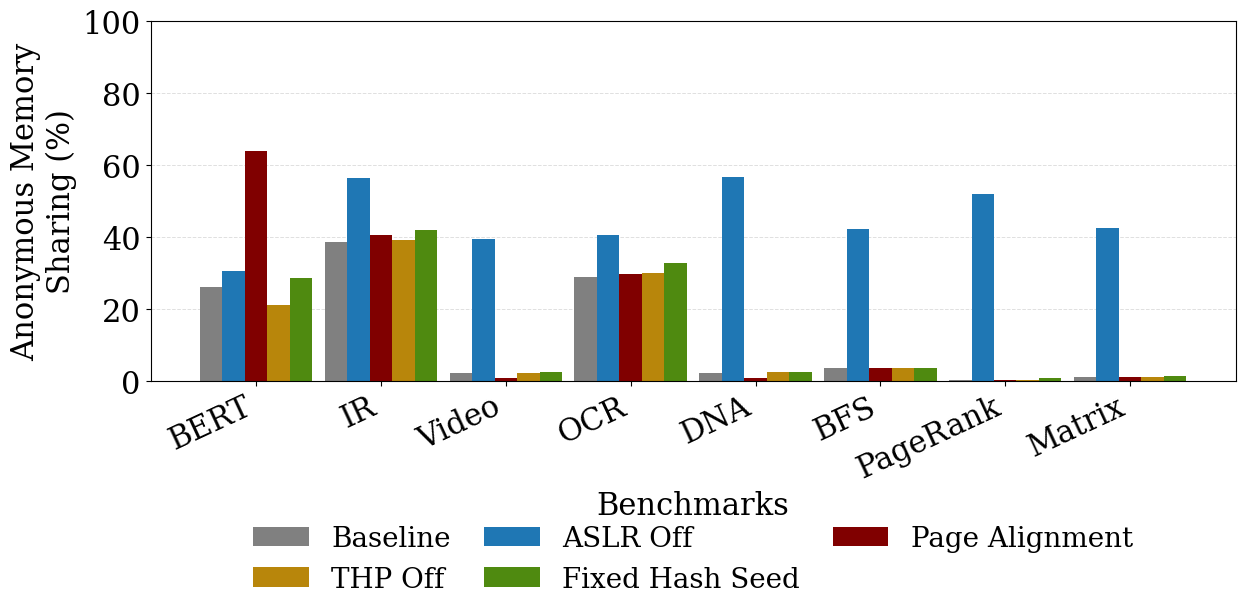}
    \caption{Anonymous memory sharing among 10 same-function idle warm containers across eight serverless benchmarks under baseline and different system and runtime configurations.}
    \vspace{-0.25in}
    \label{fig:NetMemorySavings_BaselineVsAll}

\end{figure}

Figure~\ref{fig:NetMemorySavings_BaselineVsAll} reveals that disabling ASLR consistently improves anonymous memory sharing, but its effectiveness varies substantially across workloads. While BERT, Node.js OCR, and Image Recognition achieve improvements of only 4.2, 11.7, and 17.7 percentage points, respectively, Video Processing, Graph BFS, Matrix Multiplication, Graph PageRank, and DNA Visualization achieve considerably larger gains of 37.4, 38.6, 41.3, 51.5, and 54.4 percentage points, respectively. This disparity raises an important question: why are some functions more sensitive to ASLR than others?

As discussed in Section~\ref{sec:sustemLevelFactorsLimitingMemorySharing}, ASLR introduces variability in memory contents through address-dependent data values. Since a single differing pointer value can prevent the deduplication of an otherwise identical memory page, its impact may extend beyond the memory occupied by pointers themselves. Consequently, the extent to which ASLR limits anonymous memory sharing may depend not only on the presence of pointers but also on how widely they are distributed across memory pages. To investigate this relationship, we correlate the proportion of anonymous pages containing pointers with the sharing improvements achieved by disabling ASLR.

\begin{figure}[t]
    \centering
    \includegraphics[width=0.70\linewidth]
    {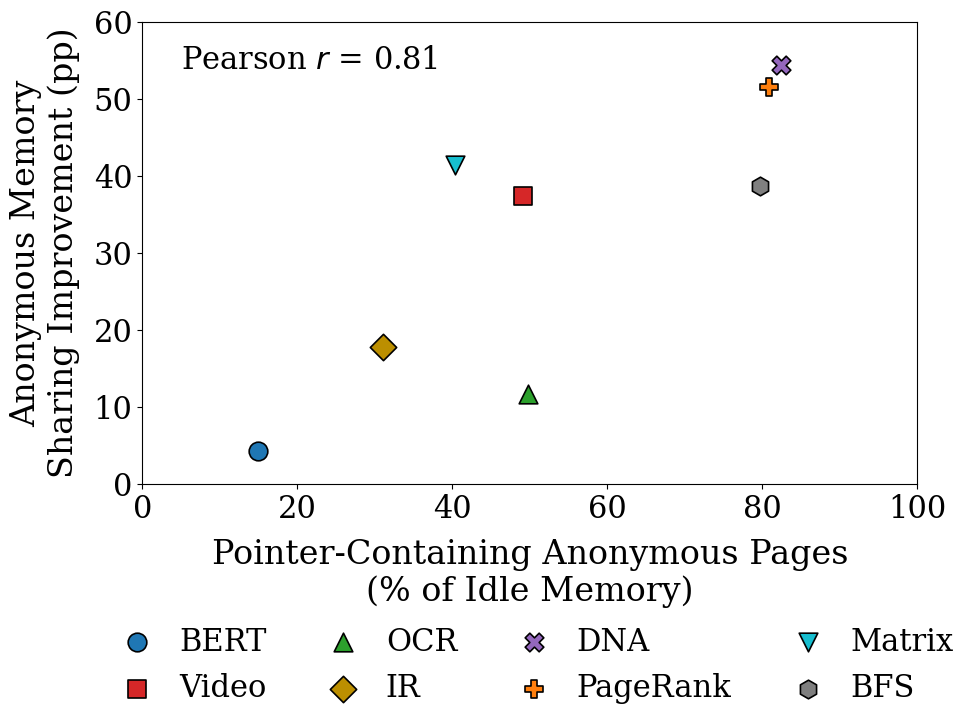}
    \caption{Correlation between pointer-containing anonymous pages as a fraction of idle memory and memory sharing gains from disabling ASLR.}
    \vspace{-0.22in}
    \label{fig:anonPagesContainingPointers}

\end{figure}

Figure~\ref{fig:anonPagesContainingPointers} reveals a strong positive correlation (Pearson $r=0.81$), suggesting that the effectiveness of disabling ASLR is closely associated with the underlying memory characteristics of individual functions. DNA Visualization, Graph PageRank, and Graph BFS exhibit relatively high proportions of pointer-containing pages and substantial sharing improvements, whereas BERT exhibits the lowest proportion and the smallest improvement. This relationship suggests that the prevalence of pointer-containing pages could provide a measurable basis for identifying functions whose anonymous memory sharing is particularly constrained by ASLR.

\subsubsection{Runtime Hash Randomization}

Even when containers retain logically identical data, language runtimes can introduce variability in its underlying memory representation through hash randomization. To isolate the influence of hash-dependent differences on anonymous memory sharing, we configure the language runtimes to use identical hash seeds across containers. For Python-based benchmarks, we assign a constant integer value (42 in our experiments) to the environment variable \texttt{PYTHONHASHSEED}, while for Node.js OCR, we configure the V8 runtime using \texttt{hash-seed}. We measure anonymous memory sharing among 10 same-function idle warm containers with all other configurations unchanged.

Unlike ASLR, controlling runtime hash randomization yields relatively modest improvements when applied independently. As shown in Figure~\ref{fig:NetMemorySavings_BaselineVsAll}, BERT, Image Recognition, and Node.js OCR exhibit improvements of approximately 2.5, 3.2, and 3.9 percentage points, respectively, while the remaining benchmarks exhibit negligible changes.

These modest improvements, however, do not necessarily imply that hash-dependent variability is insignificant. Since anonymous memory sharing requires byte-identical pages, eliminating one source of variability may provide limited benefits if other differences persist within the same pages. For instance, pages containing identical hash values may still contain different pointer values or store identical data at different offsets. Consequently, the benefits of controlling runtime hash randomization may become more pronounced when other sources of variability are addressed simultaneously. This highlights the limitations of addressing individual factors in isolation and motivates our subsequent investigation of their combined effects.

\subsubsection{Memory Allocation and Page Alignment}
\label{sec:PageAlignment}

Having examined variability in data contents, we next investigate how differences in data placement can limit anonymous memory sharing (Figure~\ref{fig:FactorsLimitingSharing}\textcircled{2}). Even when containers retain identical data values, differences in their placement relative to page boundaries can prevent the formation of byte-identical pages. To characterize the impact of data placement, we modify the memory allocation behavior of containers using the glibc environment variable \texttt{MALLOC\_MMAP\_THRESHOLD\_}. This parameter determines the allocation-size threshold at or above which glibc generally uses \texttt{mmap()} instead of allocating memory from the conventional heap. Lowering this threshold encourages more allocations to use separate, page-aligned memory mappings, potentially improving the consistency of data placement across containers.

We replace the default dynamically adjusted allocation threshold with a fixed value of 64 KiB. Unlike disabling ASLR, which improves anonymous memory sharing across all eight benchmarks, modifying memory allocation behavior predominantly benefits a single workload. As shown in Figure~\ref{fig:NetMemorySavings_BaselineVsAll}, BERT's anonymous memory sharing increases from 26.2\% to 64.0\%, a substantial gain of 37.8 percentage points. Image Recognition and Node.js OCR exhibit modest improvements of 1.8 and 0.8 percentage points, respectively, while the remaining benchmarks exhibit negligible changes. BERT's disproportionately large improvement motivates a closer examination of its underlying memory allocation characteristics.

Since the modified allocation policy primarily affects allocations above the selected threshold, its effectiveness may depend on how much of a function's memory originates from large allocations. To investigate this relationship, we characterize the allocation-size distribution of each benchmark under the baseline configuration, measuring the volume of allocations at or above 64 KiB relative to the total measured allocation volume.

Table~\ref{tab:live_allocations} reveals a distinctive characteristic of BERT: allocations of at least 64 KiB account for 81.9\% of its measured allocation volume (431.5 MiB out of 526.9 MiB), a substantially larger proportion than in any other benchmark. Consequently, a much larger fraction of BERT's allocated memory can potentially benefit from the modified allocation policy, providing an explanation for its pronounced improvement in anonymous memory sharing.

These findings suggest that the allocation-size distribution, much like pointer prevalence for ASLR, provides a measurable basis for identifying workload-specific sharing limitations. Platforms could selectively apply allocation policies to functions whose memory is dominated by large allocations.

\begin{table}[t]
\centering
\caption{Memory allocation volume and large-allocation share across eight serverless benchmarks.}
\label{tab:live_allocations}

\renewcommand{\arraystretch}{1}
\setlength{\tabcolsep}{2pt}

\begin{tabular*}{0.9\columnwidth}{@{\extracolsep{\fill}}lrrr@{}}
\toprule
\multirow{2}{*}{\textbf{Benchmark}}
& \multicolumn{3}{c}{\textbf{Allocation Volume}} \\
\cmidrule(lr){2-4}
& \shortstack[c]{\textbf{Total}\\\textbf{(MiB)}}
& \shortstack[c]{\textbf{$\geq$ 64 KiB}\\\textbf{(MiB)}}
& \shortstack[c]{\textbf{$\geq$ 64 KiB}\\\textbf{(\%)}} \\
\midrule
BERT                  & 526.9 & 431.5 & 81.9 \\
Image Recognition     & 97.1  & 6.3   & 6.5  \\
Video Processing      & 3.2   & 0.6   & 19.8 \\
Graph BFS             & 7.7   & 1.3   & 17.2 \\
Matrix Multiplication & 6.1   & 0.9   & 14.9 \\
Graph PageRank        & 4.2   & 0.9   & 21.9 \\
NodeJS OCR            & 5.6   & 1.7   & 30.6 \\
DNA                   & 6.1   & 0.9   & 14.9 \\
\bottomrule

\end{tabular*}
\vspace{-0.25in}
\end{table}

\subsubsection{Transparent Huge Pages (THP)}

While variability in data contents and placement influences the formation of byte-identical memory pages, memory-management granularity can influence how these pages are processed for deduplication (Figure~\ref{fig:FactorsLimitingSharing}\textcircled{3}). To isolate the influence of memory-management granularity, we compare anonymous memory sharing among 10 same-function idle warm containers with THP enabled and disabled, while keeping other configurations unchanged.

Unlike ASLR and memory allocation, disabling THP yields negligible improvements across the evaluated benchmarks. As shown in Figure 7, the maximum improvement in anonymous memory sharing is only 1.1 percentage points. This limited impact motivates an investigation into whether huge pages are rarely utilized or whether their presence does not necessarily impede deduplication.

Examining actual huge-page utilization reveals that BERT is the only benchmark utilizing THP, with approximately 1488 MiB of memory backed by huge pages. The absence of huge-page utilization explains why the remaining benchmarks do not benefit substantially from disabling THP. However, the negligible improvement observed for BERT, despite its substantial huge-page utilization, suggests that KSM can effectively accommodate huge-page-backed memory.

To investigate this possibility, we monitor the \textit{thp\_split\_page} kernel counter, which records huge-page splitting events. With KSM enabled, the counter increases by 746 during deduplication, corresponding to 1492 MiB of 2 MiB huge pages. This closely matches BERT's observed huge-page utilization of 1488 MiB. In contrast, no splitting events are observed when KSM is disabled, providing evidence that huge-page splitting is associated with the deduplication process.

These findings reveal an important distinction between THP and the previously examined factors. Whereas ASLR, runtime hash randomization, and data placement can prevent the formation of byte-identical pages, KSM can accommodate differences in memory-management granularity by splitting huge pages into base pages. Consequently, disabling THP provides little additional sharing benefit in our evaluated workloads, suggesting that THP need not necessarily be disabled to achieve substantial anonymous memory sharing.

\subsection{Combined Effects of Multiple Factors}
\label{sec:combinedEffectOfMultipleFactors}

Our experimental characterization in Section \ref{sec:individualEffectsOfSystemLevelFactors} reveals that individual system- and runtime-level factors influence anonymous memory sharing to different extents across serverless workloads. However, addressing one factor may leave other limitations related to data contents, data placement, or memory-management granularity unresolved. We therefore investigate how much additional sharing potential can be realized by addressing these factors collectively.

\begin{figure}[t]
    \centering
    \includegraphics[width=0.92\linewidth]
    {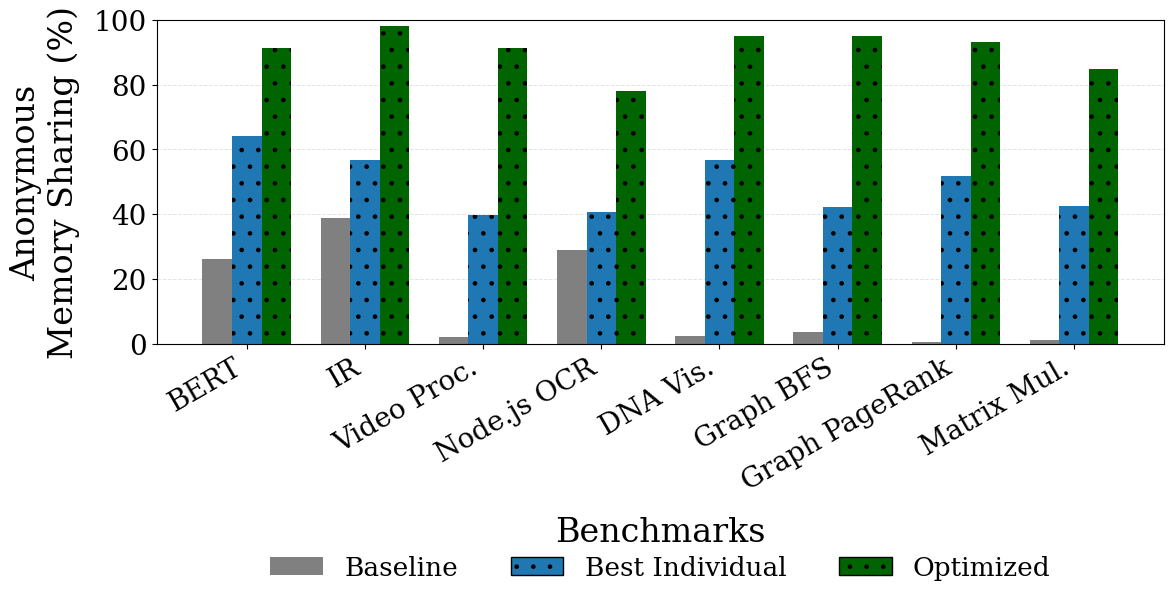}
    \caption{Anonymous memory sharing among 10 same-function idle warm containers under baseline, best individual, and optimized configurations.}
    \vspace{-0.22in}
    \label{fig:combined_effect_optimized}

\end{figure}

For each benchmark, we compare three configurations: (1) the baseline with default system and runtime settings, (2) the individual configuration that achieves the highest anonymous memory sharing, and (3) the optimized configuration with ASLR and THP disabled, runtime hash randomization controlled using fixed seeds, and the modified memory allocation threshold. We measure anonymous memory sharing among 10 same-function idle warm containers under each configuration.

Figure~\ref{fig:combined_effect_optimized} reveals that even the most effective individual optimizations leave substantial sharing potential unrealized. Compared to their best individual configurations, all eight benchmarks achieve additional improvements ranging from 27.4 to 52.7 percentage points under the optimized configuration. Graph BFS and Video Processing exhibit the largest additional gains, increasing from 42.3\% to 95\% and from 39.6\% to 91.2\%, respectively. Even BERT, which achieves the highest sharing under an individual configuration, improves substantially from 64.0\% to 91.4\%.

The benefits become particularly striking when compared against the baseline. Graph PageRank, DNA Visualization, Graph BFS, and Video Processing transition from negligible anonymous memory sharing (less than 4\%) to over 90\% sharing. Overall, six of the eight benchmarks exceed 90\% anonymous memory sharing, with Image Recognition reaching 98\%. These results reveal substantial memory-sharing potential that remains largely hidden under default system and runtime configurations.

The substantial gains over the best individual configurations indicate that multiple sources of variability can jointly limit anonymous memory sharing. In particular, the modest improvements from controlling runtime hash randomization alone do not necessarily imply that hash-dependent variability is insignificant. Since KSM requires byte-identical pages, eliminating differences in hash values may provide limited benefits if pointer values or data placement still differ. Consequently, individual optimizations may substantially underestimate the sharing potential achievable by collectively addressing these factors.

Together, these findings demonstrate that extensive anonymous memory sharing is achievable even among independently initialized same-function idle warm containers, without introducing additional memory-sharing mechanisms. This motivates reconsidering how serverless platforms account for the physical memory requirements of coexisting containers.

\section{Benefits of Sharing-Aware Serverless Memory Management}
\label{sec:simulation}

Our experimental characterization demonstrates that the aggregate physical memory consumption of coexisting same-function idle warm containers can be substantially lower than the sum of their individual memory footprints. However, conventional additive memory accounting overlooks this reduction, potentially limiting the number of containers retained within a fixed memory budget. An important question, therefore, is how accounting for native memory sharing influences serverless performance under realistic invocation patterns and memory constraints. To examine this, we conduct a trace-driven simulation that incorporates the experimentally measured memory-sharing characteristics of serverless functions into memory budgeting.

\subsection{Simulation Methodology}

We develop a trace-driven serverless simulator combining real-world invocation patterns from the Huawei serverless trace~\cite{serverless_cold_starts} with experimentally measured memory footprints and cold-start overheads from our eight benchmarks. We map eight functions from the trace to these benchmarks, preserving their invocation patterns and concurrent demand while incorporating the measured memory and execution characteristics of the corresponding benchmarks.

\begin{figure*}[!t]
    \centering
    \includegraphics[width=\textwidth]
    {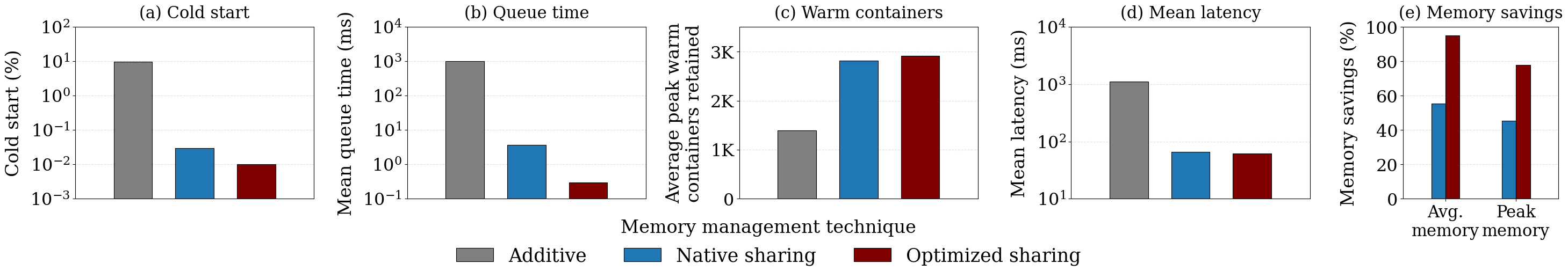}
    \caption{Impact of sharing-aware memory accounting on serverless performance and warm-container capacity under a 256 GiB memory budget (a–d), and memory savings without memory constraints (e).} 
    \vspace{-0.22in}
    \label{fig:simulation_results}
\end{figure*}

To isolate the impact of accounting for native memory sharing, we evaluate three memory-accounting configurations: (1) Additive Accounting, which treats each container as an independent memory consumer; (2) Baseline (Native) Sharing, which accounts for the memory sharing realized under default system and runtime configurations; and (3) Optimized Sharing, which incorporates the memory sharing achieved through the combined system- and runtime-level optimizations. The latter configuration is characterized in Section~\ref{sec:combinedEffectOfMultipleFactors}.

For the additive configuration, the aggregate memory requirement of same-function containers is estimated by multiplying the memory footprint of the first container by the number of resident containers. In contrast, the sharing-aware configurations estimate aggregate memory consumption using the experimentally measured memory footprints at different container counts. This captures the diminishing physical memory cost of retaining additional same-function containers, which conventional additive accounting overlooks.

The simulator models container provisioning, invocation execution, warm-container retention, eviction, and request queuing under a fixed memory budget. Each container serves at most one invocation at a time, and additional containers are provisioned when concurrent demand cannot be accommodated by available warm containers. Following execution, containers remain eligible for reuse for up to 600 seconds.

We evaluate 88 million invocations over a four-hour trace under a fixed memory budget of 256 GiB. All three configurations use identical invocation patterns, benchmark execution characteristics, and container-management policies, differing only in how the physical memory requirements of coexisting same-function containers are accounted for. This isolates the performance benefits of sharing-aware memory accounting. We additionally evaluate the three configurations without a memory budget constraint to quantify reductions in average and peak memory consumption relative to additive accounting.

\subsection{Simulation Results and Implications}

Figure~\ref{fig:simulation_results} reveals two complementary benefits of sharing-aware memory accounting: extracting greater performance from existing memory capacity (a–d) and reducing the physical memory capacity required to accommodate the same workload (e).

The cost of overlooking native memory sharing is immediately apparent in cold-start frequency. As shown in Figure~\ref{fig:simulation_results}(a), nearly one in ten invocations (9.8\%) experiences a cold start under additive accounting. Simply accounting for the memory already shared among containers reduces this rate to 0.03\%, with optimized sharing further reducing it to 0.01\%. This reduction of nearly three orders of magnitude reveals how conventional additive accounting can create artificial memory pressure, unnecessarily limiting warm-container availability.

The consequences of this overestimation extend beyond cold starts. Under concurrent invocation demand, insufficient memory availability forces requests to wait for resources, resulting in a mean queuing delay of approximately 1 second under additive accounting (Figure~\ref{fig:simulation_results}(b)). Native sharing reduces this delay to 3.7 ms, and optimized sharing further reduces it to 0.3 ms. The underlying reason for these improvements becomes evident when examining warm-container capacity. As shown in Figure~\ref{fig:simulation_results}(c), the average peak number of retained warm containers increases from 1.4K under additive accounting to 2.8K under native sharing and 2.9K under optimized sharing. Thus, even without optimizations, accounting for native sharing more than doubles warm-container capacity within the same physical memory budget.

Together, the reductions in cold starts and queuing delays reduce mean invocation latency from 1104.7 ms to 66 ms under native sharing and 62.2 ms under optimized sharing (Figure~\ref{fig:simulation_results}(d)). Notably, accounting for native memory sharing alone delivers most of the observed performance benefits. This demonstrates that substantial performance improvements remain achievable simply by recognizing the sharing already supported by existing operating-system mechanisms.

Accounting for existing memory sharing captures most of the latency reduction, while further optimization substantially reduces the physical memory required to serve the same workload. Without memory budget constraints, Figure \ref{fig:simulation_results}(e) shows that native sharing reduces average and peak memory consumption by 55.5\% and 45.4\%, respectively, relative to additive accounting. Optimized sharing further increases these savings to 95.2\% and 77.8\%, respectively. In other words, under optimized sharing, the same workload requires less than a quarter of the peak memory and approximately one-twentieth of the average memory estimated under additive accounting.

These findings expose two distinct costs of overlooking memory sharing: lost performance when memory is constrained and inflated estimated memory requirements when capacity is unconstrained. Accounting for native memory sharing can recover substantial performance benefits using existing OS mechanisms, while further optimizing sharing can substantially reduce physical memory demand. Together, these opportunities motivate explicitly incorporating native memory sharing into serverless resource-management decisions.

\section{Implications for Serverless Memory Management}

Our findings demonstrate that a container's physical memory cost depends on other resident same-function containers. This challenges the conventional abstraction of containers as independent memory consumers and motivates managing their aggregate physical memory needs, opening opportunities for memory accounting, warm-container caching, and placement.

\textit{Function-Specific Optimization and Memory Accounting.} Section~\ref{sec:experimentalStudy} shows that the effectiveness of system- and runtime-level optimizations depends on function-specific memory characteristics. The proportion of pointer-containing anonymous pages strongly correlates with sharing gains from disabling ASLR (Pearson $r = 0.81$). Similarly, allocations of at least 64 KiB account for 81.9\% of BERT's measured allocation volume, and modifying the mmap allocation threshold improves its anonymous memory sharing by 37.8 percentage points. Although controlling runtime hash randomization and disabling THP individually provide limited improvements, collectively addressing the four factors substantially improves anonymous memory sharing across all evaluated benchmarks. These measurable characteristics could help platforms identify function-specific sharing limitations and selectively configure system and runtime mechanisms rather than optimizing uniformly across workloads.

Maximizing memory sharing must not compromise security. ASLR and runtime hash randomization improve security by introducing unpredictability into memory addresses and hash values, respectively. Uniformly disabling these mechanisms across multi-tenant serverless platforms may introduce security risks. Configurations could instead be coordinated within common trust domains, such as containers executing the same function for the same user. Platforms could assign a randomly selected hash seed to each trust domain and reuse it across its containers, reducing hash-dependent variability while avoiding a globally fixed seed. Similarly, ASLR could be selectively disabled for workloads whose security requirements permit it. These considerations motivate security-aware memory-sharing optimizations that balance sharing potential against workload-specific security and tenant isolation requirements.

To account for the actual sharing, platforms could group same-function containers per worker under a common parent memory cgroup while retaining individual cgroups for resource isolation. Aggregate memory measurements during container creation and termination could support dynamic estimates of marginal physical memory costs: the memory required by an additional container or released upon eviction. Such function-specific profiles could inform memory budgeting, retention, and placement decisions.

\textit{Sharing-Aware Container Caching.} FaaSCache~\cite{fuerst_faascache_2021} determines container retention priorities based on invocation frequency, initialization cost, and memory footprint, while CIDRE~\cite{liu_concurrency-informed_2025} additionally considers function-level concurrency and resident warm-container counts. However, neither explicitly accounts for physical memory sharing. Our findings in Section \ref{sec:naturallyOccuringMemorySharing} challenge a fundamental assumption of memory-based eviction: evicting a container with substantial memory sharing may release little physical memory despite its large individual footprint, while reducing the capacity to serve concurrent invocations. Caching policies could therefore prioritize containers by their marginal physical memory costs rather than individual footprints, dynamically adjusting retention and eviction decisions as same-function container populations and sharing relationships evolve.

Native memory sharing could also inform state-management decisions in Medes~\cite{medes}, which balances memory consumption and invocation latency by maintaining containers in warm or deduplicated states. For containers already exhibiting substantial native sharing, state conversion may incur restoration overhead without releasing much additional physical memory. Medes could incorporate native sharing into its state-selection policy, prioritizing conversions that release the most additional physical memory relative to expected restoration costs.

\textit{Sharing-Aware Container Placement.} Section~\ref{sec: memory_accounting_os_level_sharing} reveals substantially greater sharing among same-function than different-function containers. This introduces a dimension of locality: a new container's physical memory cost can depend on its placement. Locality-aware load balancing~\cite{fuerst_locality_aware_load_balancing_2022} could incorporate memory-sharing locality alongside warm-container availability and worker load. Platforms could estimate marginal physical memory costs of provisioning on candidate workers using resident container counts and function-specific memory profiles. Workers hosting same-function containers may accommodate additional instances at much lower memory costs, favoring colocation for functions with high concurrency. However, placement decisions should also consider CPU availability, security isolation requirements, and additional memory requirements during concurrent execution to avoid resource contention.

These directions favor sharing-aware over container-centric serverless resource management. Recognizing container footprint interdependence could guide optimization, budgeting, caching, and placement to improve resource utilization and invocation performance without extra physical memory.

\section{RELATED WORK}

Prior research has explored various approaches to mitigating cold-start latency through prewarming, caching, and scheduling. Workload-aware prewarming~\cite{shahrad_serverless_in_the_wild_2020} predicts future invocation demand, while IceBreaker~\cite{icebreaker} exploits server heterogeneity to improve prewarming and keep-alive decisions. SOCK~\cite{oakes_sock_2018} accelerates container provisioning through optimized container primitives and Zygote-based reuse. FaaSCache~\cite{fuerst_faascache_2021} optimizes container keep-alive and eviction decisions, while FLAME~\cite{flame} coordinates warm-container retention through centralized cache management. RainbowCake~\cite{yu_rainbowcake_2024} combines layer-wise prewarming, caching, and container sharing. Locality-aware scheduling~\cite{fuerst_locality_aware_load_balancing_2022} and Pagurus~\cite{pagurus_atc22} further improve container reuse through invocation placement and cross-function container repurposing, respectively. Despite these advances, warm-container management remains fundamentally constrained by the memory required to retain initialized containers, limiting how many warm containers can coexist under a fixed memory budget.

Another line of research reduces initialization overhead and memory consumption through snapshotting, compression, and memory offloading. SEUSS~\cite{cadden_seuss_2020} and Prebaking~\cite{prebaking_middleware20} reuse initialized execution environments through snapshotting and checkpoint/restore mechanisms. Catalyzer~\cite{catalyzer_asplos20}, FaaSnap~\cite{faasnap_eurosys22}, REAP~\cite{reap_asplos21}, and Snapipeline~\cite{snapipeline_socc24} further optimize snapshot-based initialization and restoration. Beyond snapshotting, CodeCrunch~\cite{roy2024codecrunch} employs function compression, FaaSMem~\cite{xu_faasmem_2024} reduces local memory consumption through memory offloading, and OFC~\cite{ofc_eurosys21} exploits unused memory reservations for distributed caching. While these approaches improve initialization efficiency or memory utilization through additional mechanisms, our work characterizes the physical memory sharing already achievable among coexisting, directly reusable warm containers.

Memory commonality has also been exploited through alternative execution and isolation models. Photons~\cite{duki2020photons} accommodates concurrent same-function invocations within a shared container, while SAND~\cite{akkus_sand_2018} and Faasm~\cite{faasm_atc20} employ lightweight isolation mechanisms to improve resource efficiency. In contrast, our work characterizes memory sharing among independently initialized containers without modifying their execution or isolation models.

Other systems exploit memory redundancy through specialized deduplication mechanisms. 
UPM~\cite{qiu2023upm} introduces application-guided page merging during function execution, targeting memory contents that may vary across invocations and persist only briefly. In contrast, our work focuses on the idle warm state, where largely stable memory contents provide persistent opportunities for native memory sharing. Medes~\cite{medes} reduces this memory overhead by converting warm containers into compact, deduplicated states that require restoration before reuse. CPC~\cite{cpc_pact25} enables proactive page sharing across serverless microVMs through coordinated file deduplication and page-cache management. While these approaches exploit memory redundancy, they introduce additional mechanisms for deduplication, state transformation, or memory coordination. Prior work~\cite{performance_analysis_of_serverless_on_cvm} also highlights the importance of same-function memory sharing in confidential serverless environments. However, the extent of native memory sharing among directly reusable warm containers and the factors limiting its realization remain insufficiently understood.

Our findings complement these approaches by exposing memory-sharing opportunities that conventional serverless memory management overlooks. Accounting for and optimizing native memory sharing can improve memory budgeting, warm-container retention, and invocation performance without adding new deduplication or state-restoration mechanisms.

\section{CONCLUSIONS}

This study highlights native OS memory sharing as an overlooked opportunity to improve serverless memory efficiency. Same-function idle warm containers exhibit substantially greater sharing than different-function containers, with sharing remaining largely stable across varying inputs and successive invocations. The significance of this opportunity is reinforced by the dominance of functions exhibiting concurrency in resident memory demand in the Huawei trace. Although four system- and runtime-level factors—ASLR, runtime hash randomization, memory allocation and page alignment, and THP—limit anonymous memory sharing to varying extents, addressing them collectively improves sharing by up to 93 percentage points, with six of eight benchmarks exceeding 90\%.

The practical benefits of realizing these sharing opportunities are demonstrated through trace-driven simulation. Accounting for existing sharing alone reduces the cold-start rate from nearly 10\% to 0.03\%, mean queuing delay from 1 s to 3.7 ms, and mean invocation latency from 1104.7 ms to 66 ms within the same memory budget. Further optimization improves performance and, without memory constraints, reduces average memory requirements by 95.2\%, relative to additive accounting.

Overall, our findings challenge the conventional view of containers as independent memory consumers. Treating native memory sharing as a first-class consideration in memory budgeting, container retention, eviction, and placement presents a significant and underexploited opportunity to improve both serverless performance and infrastructure efficiency.

\bibliographystyle{IEEEtran}
\bibliography{references_ieee_no_online_links}

\end{document}